\documentclass[10pt,A4,conference]{IEEEtran}

\usepackage{geometry}
 \usepackage{authblk}           %% Required for author commands used
\usepackage[T1]{fontenc}
\usepackage{cite}
\usepackage{balance}
\usepackage[export]{adjustbox}
\usepackage{multirow}

\usepackage{url}           % Pour les URLs
\usepackage[bookmarks=false]{hyperref}

\ifCLASSOPTIONcompsoc
 \usepackage[caption=false,font=normalsize,labelfont=sf,textfont=sf]{subfig}
\else
 \usepackage[caption=false,font=footnotesize]{subfig}
\fi

\usepackage{algorithm}
\usepackage[noend]{algpseudocode}                       %%% With 'noend', there will be no 'End If' inserted after 'If'
\usepackage{amssymb}
\usepackage{amsthm}
\usepackage{array}
\usepackage{graphicx}
\usepackage{lettrine}
\usepackage{epsf} 
\usepackage{psfrag}
\usepackage[usenames,dvipsnames]{pstricks}
\usepackage{pst-grad} % For gradients
\usepackage{pst-plot} % For axes
\usepackage[space]{grffile} % For spaces in paths
\usepackage{etoolbox} % For spaces in paths
\usepackage{url}
\usepackage{soul}

\usepackage{amsmath}

\definecolor{commblue}{RGB}{0,96,172}
\definecolor{groseille}{RGB}{181,31,31}

\usepackage{setspace}
\begin{document}

\title{Early Reactive Jamming Detection in LoRaWAN for Resource-Constrained Gateways }

%TODO; Add the emails to the authors
\author[*]{Sainey Danso}
\author[*]{Amavi Dossa}
\author[$\circ$]{Ana-Maria Dr\u{a}gulinescu}
\author[*]{El Mehdi Amhoud}
\affil[$^*$]{College of Computing, Mohammed VI Polytechnic University (UM6P), Benguerir, Morocco} 
\affil[$^\circ$]{%
AIoT-Xplorer Lab, Telecommunications Department, Politehnica Bucharest, Bucharest, Romania\authorcr
Emails: ({sainey.danso, amavi.dossa, elmehdi.amhoud})@um6p.ma, ana.dragulinescu@upb.ro
}

\maketitle
\begin{abstract}
The rapid growth of Internet of Things deployments has increased the vulnerability of wireless networks to security threats, particularly reactive jamming in low power wide area networks, such as LoRaWAN. Reactive jamming poses a severe yet difficult to detect threat due to its selective and signal synchronized interference behavior, rendering detection methods based on network layer metrics largely ineffective for real-time deployment.
This paper presents a lightweight ML-based framework for reactive jamming detection in LoRaWAN that operates directly on raw in-phase and quadrature (IQ) signals. The proposed approach captures the transient temporal and spectral signatures introduced by reactive jamming, enabling early detection from short IQ observation windows under gateway-level constraints, including limited computation, memory, and real-time processing requirements. Moreover, post-training quantization further improves inference efficiency with negligible performance degradation, supporting real-time edge deployment. Experimental results demonstrate that the framework achieves a detection accuracy of up to \textbf{98\%}, while maintaining low inference latency of \textbf{1.22~ms} and a compact memory footprint of \textbf{0.03~MB}. These results demonstrate the potential of lightweight physical-layer jamming detection for LoRaWAN gateways.

\end{abstract}


\IEEEpeerreviewmaketitle

\section{Introduction}
Long-range wide area network (LoRaWAN) has become a major communication standard for Internet of Things (IoT) applications due to its long-range connectivity, energy efficiency, and cost effectiveness, enabling deployments in smart agriculture, environmental monitoring, and industrial systems \cite{diane2025systematic,khutsoane2017iot}. Its widespread adoption is further driven by chirp  modulation, low device complexity, and network scalability. However, as LoRaWAN operates in unlicensed frequency bands, leverages simple medium access control protocols, and provides limited physical-layer protection, which is highly vulnerable to denial-of-service attacks, with jamming posing a critical threat to network reliability \cite{osuorah2025vulnerabilities}.

\begin{figure}[t]
    \centering
    \includegraphics[width=0.7\linewidth]{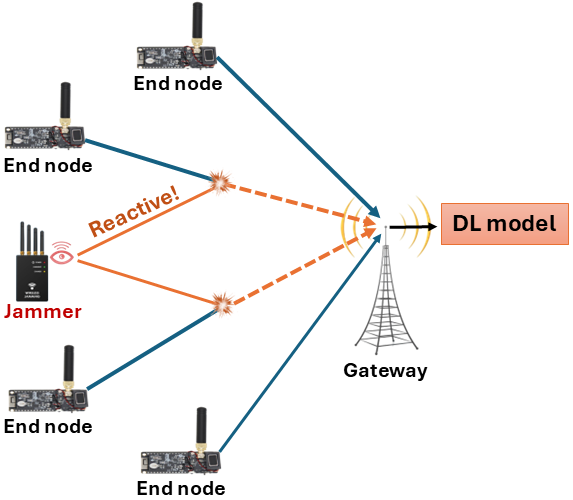}
    \caption{System overview of reactive jamming at the physical layer of a LoRaWAN network.}
    \label{fig:Network_setup}
\end{figure}

Both theoretical and experimental studies have demonstrated severe LoRaWAN performance degradation under jamming, even at low jammer power levels\cite{dossa2025impact_pimrc}. Among various attack strategies, reactive jamming is particularly effective and low-powered \cite{dossa2025impact_pimrc,huang2019experimental,Silva2025ReactiveJamming}, as the attacker remains silent until a legitimate transmission is detected and then selectively interferes with the preamble or payload, conserving energy. Fig.~\ref{fig:Network_setup} illustrates the considered LoRaWAN communication scenario, where a reactive jammer exploits physical layer activity to selectively interfere with legitimate uplink transmissions. This behavior makes reactive jammers difficult to detect using conventional signal metrics such as received signal strength indicator (RSSI) or signal-to-noise ratio (SNR), which rely on coarse metadata rather than subtle waveform distortions \cite{ruotsalainen2022lorawan,saxena2022rss}. Practical implementations using software-defined radios (SDRs) further confirm that reactive jamming can disrupt LoRaWAN communications across multiple spreading factors (SFs) \cite{Croce2020CAD}.

Existing countermeasures can be broadly categorized into protocol level defenses, statistical signal analysis, and machine learning (ML) based classification approaches \cite{sun2022recent,halder2025dynamic,sagduyu2025adversarial}. Protocol level methods, such as channel hopping or adaptive transmission, aim to mitigate jamming effects but do not provide explicit attack detection and often react too slowly to selective interference \cite{iglesias2022time}. Statistical and feature-based methods typically rely on indicators derived from power, timing, or frequency domain characteristics \cite{islam2023machine}. While effective against broadband or constant jammers, these approaches struggle to reliably distinguish reactive jamming from benign interference or channel fading. More recent ML approaches operating on raw IQ samples have shown promising results \cite{shen2023deep}. However, several approaches treat jamming primarily as a generic interference problem, overlook the attack’s reactive nature, or assume computational resources that are impractical for real-world LoRaWAN gateways \cite{ruotsalainen2022lorawan}.

In response to these challenges, this paper proposes a lightweight ML-based framework for reactive jamming detection in LoRaWAN that operates directly on physical layer IQ signals. The proposed approach captures the temporal and spectral signatures introduced by reactive jamming, enabling early detection without reliance on network layer metadata. To ensure practical deployment, the detection model is designed under strict gateway-level constraints, including limited computational resources, memory, and real-time processing capability and further optimized through post-training quantization.

We evaluate the proposed framework using experimental and synthetic LoRa signals comprising legitimate LoRa transmissions and reactive jamming signals. The results demonstrate consistent improvements over conventional ML and deep learning (DL) baselines in detection accuracy, robustness, and inference efficiency, while maintaining low latency and a compact memory footprint suitable for real-time edge deployment.

The key contributions of this paper are summarized as follows:
\begin{itemize}
    \item We formulate reactive jamming detection in LoRaWAN as a distinct physical layer security problem and highlight the limitations of existing interference-based approaches.
    \item We propose a lightweight hybrid learning architecture for early and accurate reactive jamming detection using signal-aware feature extraction and efficient attention mechanisms.
    \item We demonstrate consistent performance gains, robustness, and gateway-level feasibility compared to state-of-the-art methods.
    \item We apply post-training quantization to reduce model size and inference latency with negligible performance loss.
\end{itemize}

The remainder of this paper is organized as follows. Section II reviews the background and related work. Section III presents the system model and experimental framework. Section IV details the proposed detection approach. Section V discusses the evaluation results, and Section VI concludes the paper and outlines future research directions.

 \section{ Related Work }
\begin{figure}
    \centering  \includegraphics[width=0.85\linewidth]{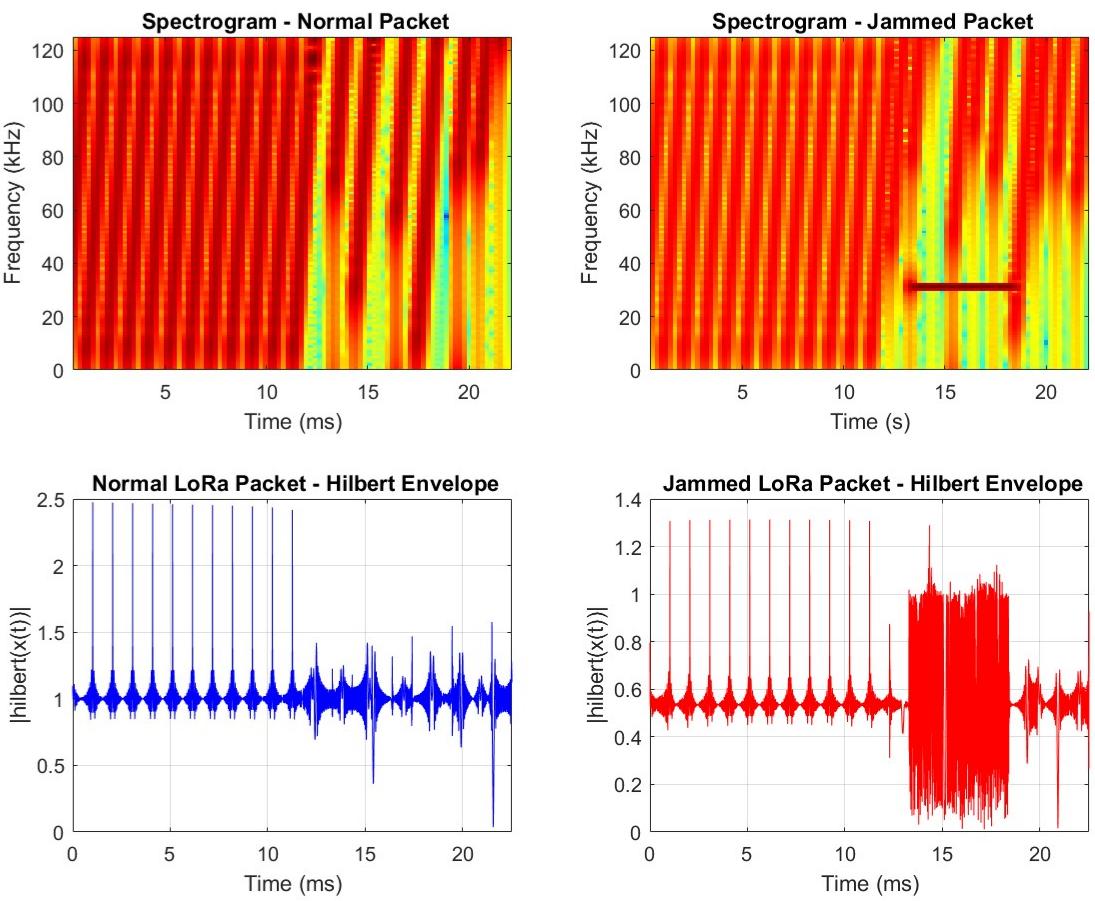}
    \caption{The spectrogram and Hilbert envelope of the signals highlighting the distinct time-frequency characteristics of legitimate and reactively jammed LoRa signals, illustrating the subtle waveform-level distortions that are difficult to capture using metadata-based indicators.}
    \label{fig:Spectrogram and Hilbert envelope}
\end{figure}

LoRa uses chirp spread spectrum (CSS) modulation, where information is encoded through linear frequency-modulated chirps. This modulation provides robustness against noise and enables reliable demodulation even below the noise floor. However, the deterministic structure of the LoRa preamble also introduces vulnerabilities at the physical layer. In particular, a reactive jammer can exploit the predictable sequence of up-chirps to detect an ongoing transmission and selectively inject interference, corrupting the payload with low energy expenditure.  Fig.~\ref{fig:Spectrogram and Hilbert envelope} illustrates representative signal patterns observed under legitimate transmission and reactive jamming within our dataset.

Unlike constant jammers that continuously transmit interference, reactive jammers remain silent until channel activity is detected. This produces short duration, energy-efficient, and covert interference that is difficult to detect using conventional energy-based sensing techniques \cite{ruotsalainen2022reactive,sun2022recent,Poisel2011Jamming,proto2024intrusion}.

Recent studies have demonstrated both theoretically and experimentally the effectiveness of reactive jamming in LoRaWAN networks. SDR implementations synchronized with LoRa transmissions show that corrupting only a small number of payload symbols can drastically reduce frame success rates across multiple spreading factors, even at low jammer power levels \cite{dossa2025impact_pimrc,Silva2025ReactiveJamming}. These attacks commonly exploit channel activity detection and the predictable CSS preamble to align interference with the payload onset, enabling targeted denial-of-service and battery exhaustion attacks through repeated retransmissions \cite{Silva2025ReactiveJamming,Croce2020CAD}.

Early approaches to jamming detection in LoRaWAN primarily rely on network-layer and metadata based indicators, including packet delivery ratio (PDR), RSSI, frame counters, and SNR \cite{Kalokidou2022LoRaJamming}. While some intrusion detection systems report high classification accuracy under controlled conditions \cite{Ruotsalainen2018LoRaIDS}, such methods typically detect attacks only after observable performance degradation has occurred. Moreover, these indicators are highly sensitive to congestion and channel variability in dense IoT deployments, leading to elevated false positive rates and limited suitability for real-time mitigation.

To overcome these limitations, recent research has demonstrated jamming detection directly from raw physical-layer I/Q samples, including detection under low-bit error rate operating conditions \cite{sciancalepore2023jamming}. Physical-layer detection has also been investigated using DL approaches designed to identify jamming before substantial communication degradation occurs \cite{alhazbi2023bloodhound}. ML and DL models operating directly on IQ data demonstrated improved detection timeliness and robustness compared to metadata-based methods. 
However, existing approaches rely on computationally intensive architectures, limiting their feasibility for deployment on resource-constrained LoRaWAN gateways and edge devices \cite{sciancalepore2023jamming}.

In contrast, this work proposes a lightweight physical-layer ML approach that enables real-time reactive jamming detection at the gateway level. By optimizing the input representation and minimizing model complexity, the proposed method achieves early attack detection within the first few payload symbols while remaining feasible for practical edge deployment.

\section{System Model and Experimental Framework}
This section presents the framework for evaluating reactive jamming in LoRaWAN networks through IQ signal analysis. It describes the data collection from the experimental setup and the preprocessing steps. Our study employs controlled quantitative experiments to characterize the behavior of reactive jammers and their impact on communication reliability using Class A devices.

\subsection{Experimental setup}
The dataset is collected using a hybrid testbed with both real-world and simulated LoRa transmissions. The hardware configuration includes TTGO-LoRa32 as the transmitter, and a USRP-2920 SDR acting as the receiver. The receiver is interfaced with a Raspberry Pi 4 and connected via Ethernet to a 2.4 GHz, 4-core laptop running GNU Radio software for real-time signal acquisition, and a portable power bank as the energy source for the transmitter.
Transmission parameters are set to SF=7, coding rate=4/8, and bandwidth=125 kHz, operating within the 433 MHz industrial, scientific, and medical band (ITU Region 1). This work focuses on a single-SF configuration as an initial evaluation; extension to multiple SFs is discussed in Section VI. Due to the control nature of the dataset, legitimate transmissions is fixed at 14 dBm. Reactive jamming is reproducibly emulated through signal-level superposition. This provides control and reproducible reactive interference, with jammer power configured to exceed the legitimate signal by 1.5–3 dB, modeling overpowered interference scenarios.

\begin{figure}[t]
    \centering
    \includegraphics[width=0.8\linewidth]{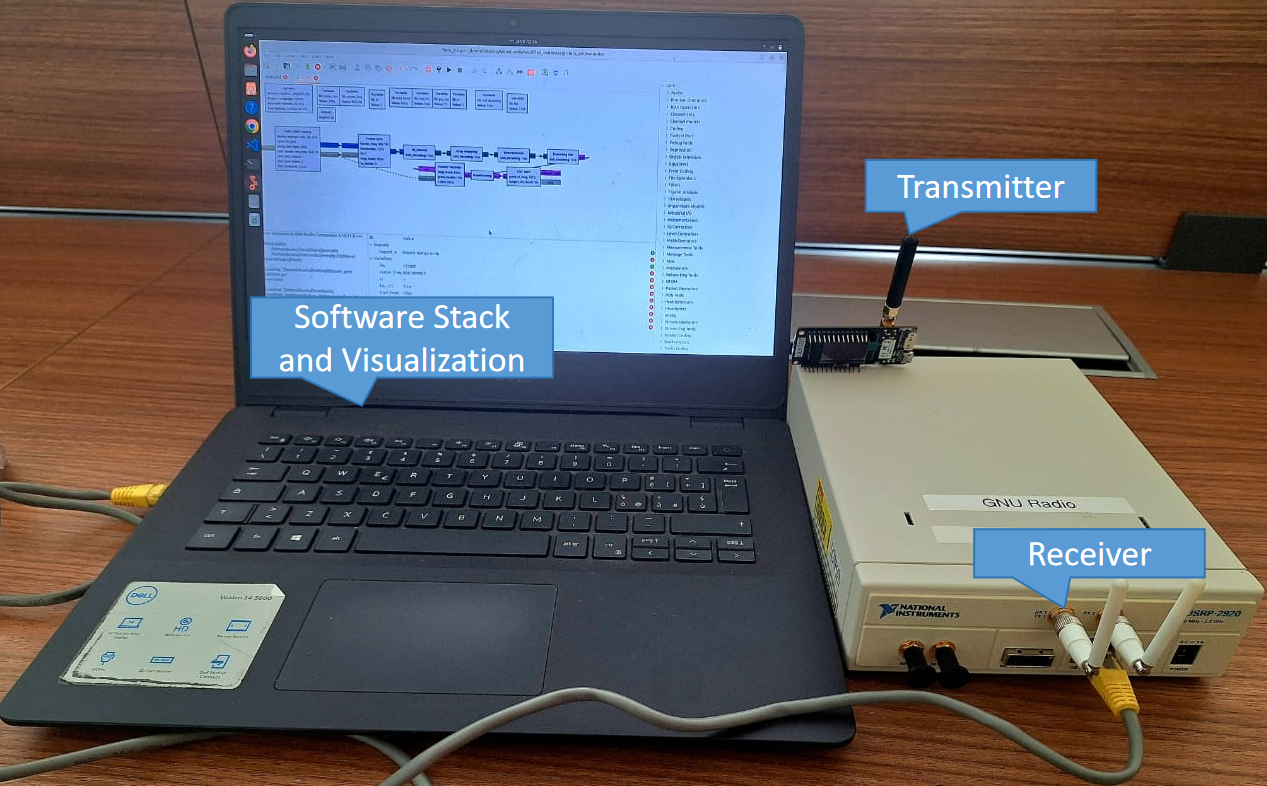}
    \caption{Components of the experimental setup used for dataset collection.}
    \label{fig:Experimental-setup}
\end{figure}

GNU Radio is used to configure the SDR, its signal processing flow, and Python scripts to handle data processing and control tasks, while MATLAB is used for post-processing to verify signal integrity and extract auxiliary signal representations for visualization and validation. Fig. \ref{fig:Experimental-setup} presents the experimental testbed used for data collection, including the LoRa transmitter, and SDR-based receiver employed to generate labeled IQ samples.

\begin{figure}[t]
    \centering
    \includegraphics[width=0.85\linewidth]{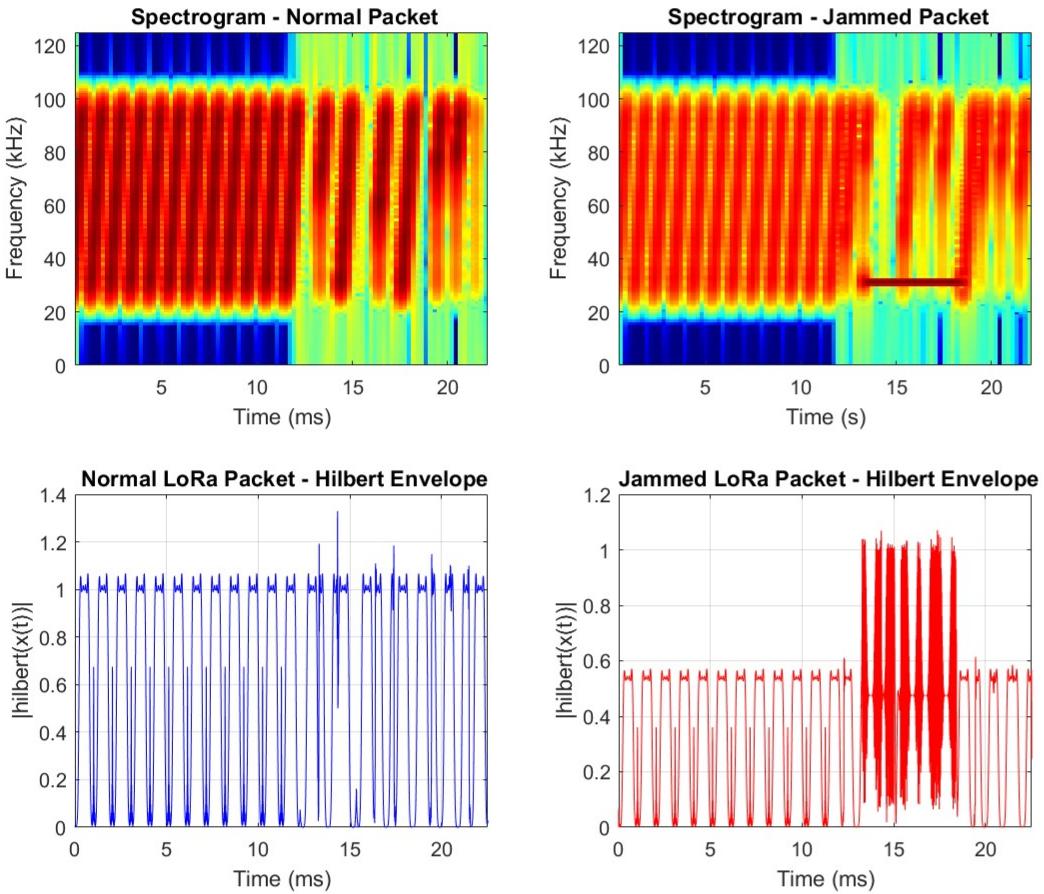}
    \caption{Spectrogram and Hilbert envelope of the preprocessed IQ samples after normalization, filtering, resampling, and length standardization use for binary jamming classification.}
    \label{fig:system_pipeline}
\end{figure}

\subsection{ Dataset Collection and Preprocessing}
 For the purpose of training our model, we built a dataset based on raw IQ data, which consists of two primary classes: normal LoRa packets and reactive jammed packets. The dataset combines 1,225 normal and 814 reactive-jammed experimental packets with 6,000 normal and 7,000 signals generated under controlled conditions. To ensure a balanced and  an adequate data required to effectively train the model. Raw IQ samples were preprocessed to remove DC offsets, normalize amplitude, and apply bandpass filtering. The Hilbert envelope, shown in Fig.~\ref{fig:system_pipeline}, captures the signal’s instantaneous amplitude and highlights energy variations, making it easier to distinguish between normal and jammed transmissions. Between $\sim$13.5--18.5~ms, a sharp rise in envelope magnitude marks the reactive jamming burst.
 
To ensure uniform input dimensions, signals were resampled and trimmed to a fixed length of 2816 samples; longer signals were centrally trimmed, while shorter signals were zero-padded. Samples were assigned with labels “0” for normal and “1” for jammed packets as a binary classifier. Detection was evaluated using short observation window.
This framework allows control evaluation of reactive jamming detection under varying environmental conditions, including time-varying propagation effects, spatial variability, and hardware-induced timing jitter.

\section{ Proposed Lightweight Detection Architecture }
To enable real-time deployment on resource-constrained gateways, we propose  a lightweight neural network optimized for IQ-based LoRa jamming detection. The architecture processes 2-channel IQ vectors of 2816 samples and is structured as follows:

\begin{itemize}
    \item 
   \textbf{Sinc Convolutional Front-End:} 
A bank of 16 learnable complex Sinc filters (kernel size K=129) extracts low level RF features directly from raw IQ samples. 
Each filter is parameterized by its cutoff frequencies, enforcing physically meaningful band-pass responses.

    \item 
    \textbf{Depthwise-Separable 1D CNN Stack: } Captures local temporal patterns of LoRa chirps with minimal computation via depthwise convolution k=5 and a $1\times 1$ pointwise convolution k=1. This mixes cross-channel features and expands dimensions from 16 to 32 to reduce parameters while boosting representational capacity.

    \item 
    \textbf{SE-Light Block:} A lightweight squeeze-and-excitation (SE) module (reduction ratio r = 8) recalibrates the 32 feature maps via channel attention to enhance discrimination against distortions with minimal overhead. This improves robustness to channel distortions and varying interference.

    \item 
    \textbf{Micro-Transformer Slice:} 
A lightweight performer-style transformer with shared weights and linear attention (model width $d=64$) captures long-range temporal dependencies with low computational overhead. Parallel global mean and max pooling aggregate the sequence into a compact fixed-length representation, preserving both overall structure and salient activations for robust interference detection.

    \item 
    \textbf{Classification Head:} Outputs probabilities over normal and jammed classes using dense layers with sigmoid activation.
\end{itemize}

\begin{figure}[t]
    \centering
    \includegraphics[width=0.8\linewidth]{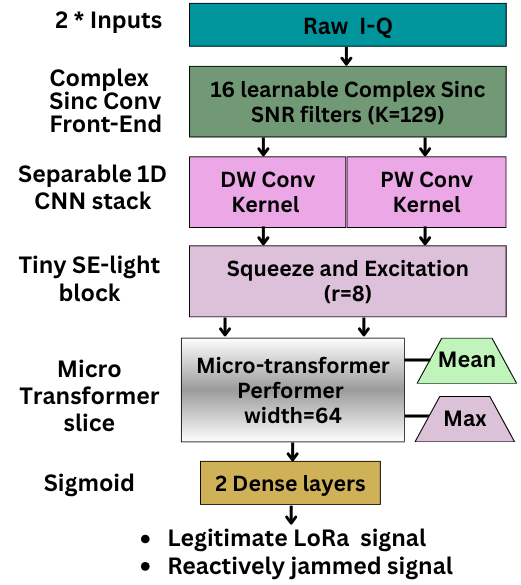}
    \caption{Architecture of the deep learning model employed.}
    \label{fig:DL_Architecture}
\end{figure}

Fig.~\ref{fig:DL_Architecture} depicts our lightweight detection architecture, designed to balance signal-awareness and computational efficiency for gateway-level deployment. The model is trained using binary cross-entropy loss and the Adam optimizer with a learning rate of 0.001. We employ ReLU activations in the hidden layers, a sigmoid activation in the output layer, and apply dropout and batch normalization for regularization to mitigate overfitting. Post-training with 8-bit quantization to reduce the model footprint for efficient edge-oriented deployment. This approach bridges the gap between high-fidelity IQ analysis and edge-level feasibility, providing early detection of reactive jamming using short observation windows.

\subsection{Training Parameters}
The processed IQ dataset is partition into training, validation, and test subsets using a 65.7/24.1/10.2 split, which reserved 3624 samples for validation and 1534 for testing to ensure statistically robust evaluation. Samples are organized as fixed-length two-channel IQ tensors and loaded into TensorFlow pipelines with per-sample normalization and shuffling applied only to the training set. The proposed model is trained for a maximum of 40 epochs using the Adam optimizer and binary cross-entropy loss, with early stopping implemented to prevent overfitting. A batch size of 64 was used throughout training. Dropout and batch normalization were incorporated to improve convergence stability and mitigate overfitting, while early validation monitoring was used to verify generalization performance. Table \ref{tab:training_parameters} shows the summary of our training parameters.

\begin{table}[H]
\centering
\caption{Training Parameters of the Proposed Model.}
\begin{tabular}{|l|c|}
\hline
\textbf{Parameter}            & \textbf{Value}        \\
\hline
Input Shape                   & 2816 $\times$ 2 (IQ samples) \\
Batch Size                    & 64                    \\
Number of Epochs              & 40                    \\
Optimizer                     & Adam                  \\
Learning Rate                 & 0.001                 \\
Loss Function                 & Binary Cross-Entropy  \\
Activation Function           & ReLU / Sigmoid        \\
Dropout Rate                  & 0.25                  \\
Regularization                & Dropout + BatchNorm   \\
Training/Validation/Test Split & 65.7\% / 24.1\% / 10.2\%     \\
Quantization Applied          & Post-training (8-bit) \\
Framework                     & TensorFlow / Keras    \\
\hline
\end{tabular}
\label{tab:training_parameters}
\end{table}

\section{RESULTS AND DISCUSSION}
This section presents the experimental evaluation of our proposed model under reactive jamming conditions using IQ domain datasets. Performance is assessed in terms of classification accuracy, precision-recall based metrics, inference latency, and model size. A comparative analysis with representative baseline approaches is also provided to highlight the lightweight yet effective nature of the proposed architecture.

\subsection{ Classification Performance and Evaluation Metrics}
\begin{figure}
    \centering
    \includegraphics[width=1.0\linewidth]{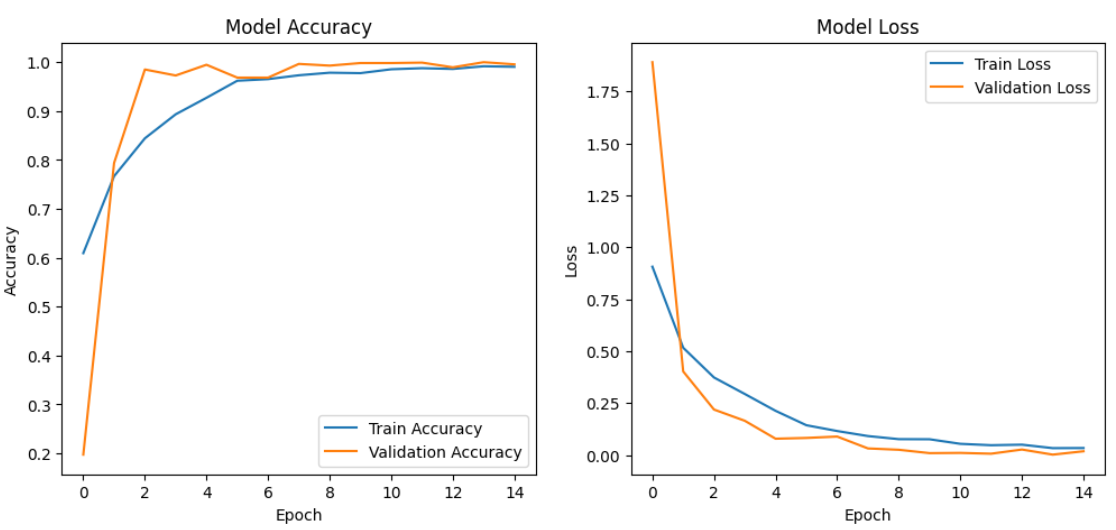}
    \caption{The graph of accuracy and loss during training.}
    \label{fig:training_graphs}
\end{figure}

The performance of our model during training can be seen in Fig.~\ref{fig:training_graphs} which illustrates the training and validation accuracy and loss curves over 40 epochs with early stopping at 14 epochs.

\begin{figure}
    \centering   \includegraphics[width=0.8\linewidth]{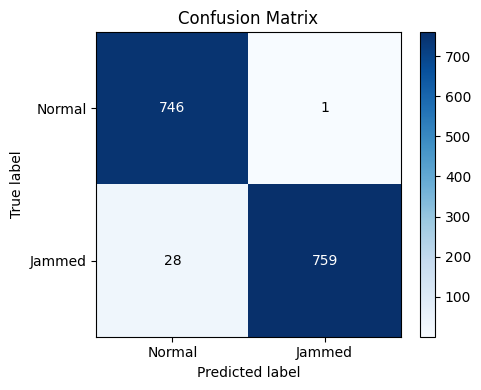}
    \caption{The graph of the confusion matrix of the proposed model on the test set.}
    \label{fig:ROC_matrix}
\end{figure}

Both curves exhibit stable convergence, with training and validation closely aligned and no divergence, indicating effective learning and strong generalization to unseen data. The model achieves a high training and validation accuracy demonstrating consistent predictive performance throughout training. Quantitative performance results are summarized in Table \ref{tab:model_performance}, which shows our model achieved a training accuracy of 97.53\% and a validation accuracy of 97.36\%. On the test dataset, our model reached an accuracy of 98.11\% with a loss of 0.0802, demonstrating strong generalization. The classifier achieved a precision of 0.998 and a recall of 0.964, resulting in an F1-score of 0.981. These results indicate a low false-positive rate and a high detection rate for jammed transmissions. 
\renewcommand{\arraystretch}{1.0}
\begin{table}[t]
\centering
\caption{Performance Evaluation of our Model}
\label{tab:model_performance}
\begin{tabular}{l l c}
\hline
\textbf{Category} & \textbf{Metric} & \textbf{ Result} \\
\hline
\multirow{2}{*}{Class Recall} 
 & Reactive Jamming & 96.4\% \\
 & Normal Signals   & 99.9\% \\
\hline
\multirow{2}{*}{Training / Validation} 
 & Training Accuracy   & 97.53\% \\
 & Validation Accuracy & 97.36\% \\
\hline
\multirow{2}{*}{Testing Performance} 
 & Test Accuracy & 98.11\% \\
 & Test Loss     & 0.0802  \\
\hline
\multirow{3}{*}{Classification Metrics} 
 & Precision & 0.998 \\
 & Recall    & 0.964 \\
 & F1-score  & 0.981 \\
\hline
\multirow{2}{*}{Efficiency Metrics} 
 & Inference Latency & 1.22 ms \\
 & Model Size        & 0.03 MB \\
\hline
\end{tabular}
\end{table}
This demonstrates consistent performance under the evaluated conditions, which attains high classification accuracy and strong generalization performance while maintaining low computational cost, and low latency.
Detection reliability and error analysis in Fig.~\ref{fig:ROC_matrix} shows the confusion matrix of our proposed model on the held-out test set. The results demonstrate a high true-positive rate, indicating reliable discrimination between reactively jammed and nominal LoRaWAN signals. The confusion matrix further confirms a low false-negative rate, which is critical for reactive jamming detection, as missed detections can result in repeated packet losses and battery exhaustion. 

The results further show that the model achieves 96.4\% reactive-jamming recall and 99.9\% normal-class recall, with 98.11\% overall accuracy. This demonstrates that the detector remains robust even under low-power and short-duration jamming conditions, where traditional metadata-based approaches often fail.

\subsection{Model Quantization and Efficiency}
To reduce the model footprint for potential edge deployment, post-training 8-bit quantization is applied using TensorFlow Lite. This optimization reduced the model size from 0.23 MB to 0.03 MB, corresponding to an 87\% reduction, and decreased inference latency from 72 ms to 1.22
ms per sample on our laptop CPU. Despite this compression, classification accuracy remained high, with only a minor decrease on test accuracy from FP32 of 98.11\% to 8-bit quantized 98.04\%. These results demonstrate that the quantized model preserves detection reliability creating an effective balance between accuracy and efficiency, while significantly improving computational efficiency, making it suitable for embedded and edge deployment.

\subsection{Performance Comparison with Existing Detection Methods}
The proposed approach was compared with several representative jamming detection methods reported in the literature, including image-based CNNs with BloodHound, statistical learning approaches, deep CNN-based narrowband interference detection, and metadata-based differencing techniques relying on RSSI or SNR variations. As summarized in Table \ref{tab:jammer_comparison}, many existing methods achieve high detection accuracy but require complex preprocessing pipelines, large model sizes, or high inference latency, which limits their suitability for real-time gateway deployment.

\begin{table}[t]
\centering
\caption{Comparison of Jamming Detection Models}
\label{tab:jammer_comparison}
\footnotesize
\renewcommand{\arraystretch}{1.05}
\begin{tabular}{l c c c c}
\hline
\textbf{Model} & \textbf{Accuracy} & \textbf{Latency} & \textbf{Comp.} & \textbf{Size} \\
\hline
BloodHound \cite{alhazbi2023bloodhound} & $>99\%$ & 500 ms & High & 44 MB \\
NB Interf. \cite{robinson2023narrowband}        & 92--99\% & $<10$ ms & High & 5 MB \\
Metadata Diff. \cite{ruotsalainen2022lorawan} & $\sim$99\% & 0.1 ms & Low & 0.1 MB \\
\textbf{Ours} & 98\% & 1.22 ms & Low & \textbf{0.03 MB} \\
\hline
\end{tabular}

\smallskip
\noindent\footnotesize{Abbreviations: Comp. = Complexity; 
NB Interf. = Narrowband Interference; 
Metadata Diff. = Metadata Differencing.}
\end{table}
The reported performance figures are taken from the respective original publications and reflect evaluation under their proposed experimental settings.

Our model operates on IQ samples, achieving low inference latency (1.22 ms), and maintains a compact footprint (0.03 MB) after quantization. While maintaining competitive detection accuracy, the proposed approach offers a substantially better balance between accuracy, latency, and model size. These characteristics make it particularly well-suited for practical LoRaWAN deployments, where gateway resources are limited and early physical-layer detection is critical.

\section{Conclusion and Future Work}
This work presents a lightweight DL framework for detecting reactive jamming attacks in LoRaWAN networks using raw IQ samples. By operating directly at the physical layer, the proposed approach avoids reliance on network-layer metadata and other signature based features, enabling fast and accurate detection under the evaluated reactive jamming conditions.
Experimental results demonstrate that our model achieves high classification accuracy (98.04\% after quantization), low inference latency (1.22 ms), and an extremely compact model size (30 KB). Compared to state-of-the-art methods, the proposed framework achieves competitive detection performance with a compact model footprint, indicating potential suitability for resource-constrained edge deployment.

Future work will extend the framework to additional jamming strategies, including unintentional collision, constant, random, and deceptive jamming, and component-wise ablation of the architecture's modules. Further directions include integration into operational LoRaWAN gateways, adaptive countermeasure design using reinforcement learning, and federated or continual learning to address evolving attack behaviors, as well as detailed energy and memory profiling on low power hardware platforms.

\bibliographystyle{IEEEtran}
\bibliography{IEEEabrv,references}

@article{diane2025systematic,
  title={A systematic and comprehensive review on low power wide area network: characteristics, architecture, applications and research challenges},
  author={Diane, Ass and Diallo, Ousmane and Ndoye, El Hadji Malick},
  journal={Discover Internet of Things},
  volume={5},
  number={1},
  pages={7},
  year={2025},
  publisher={Springer}
}

@inproceedings{khutsoane2017iot,
  title={{IoT} devices and applications based on "{LoRa/LoRaWAN}},
  author={Khutsoane, Oratile and Isong, Bassey and Abu-Mahfouz, Adnan M},
  booktitle={IECON 2017-43rd Annual Conference of the IEEE Industrial Electronics Society},
  year={2017},
  organization={IEEE}
}

@article{osuorah2025vulnerabilities,
  title={Vulnerabilities and Layered Security Threats in {LoRaWAN} Systems: A Comprehensive Survey on Physical, {MAC}, and Application Layer Weaknesses},
  author={Osuorah, Josemaria Chukwuemeka and Ahmed, Sheikh Tareq and Annamalai, Annamalai and Chouikha, Mohamed F},
  journal={IEEE Access},
  volume={13},
  pages={217939--217953},
  year={2025},
  publisher={IEEE}
}

@inproceedings{ruotsalainen2022reactive,
  title={Reactive jamming detection for {LoRaWAN} based on meta-data differencing},
  author={Ruotsalainen, Henri},
  booktitle={Proceedings of the 17th International Conference on Availability, Reliability and Security},
  pages={1--8},
  year={2022}
}

@article{ruotsalainen2022lorawan,
  title={{LoRaWAN} physical layer-based attacks and countermeasures, a review},
  author={Ruotsalainen, Henri and Shen, Guanxiong and Zhang, Junqing and Fujdiak, Radek},
  journal={Sensors},
  volume={22},
  number={9},
  pages={3127},
  year={2022},
  publisher={MDPI}
}

@book{Poisel2011Jamming,
  author    = {Richard A. Poisel},
  title     = {Modern Communications Jamming: Principles and Techniques},
  publisher = {Artech House},
  year      = {2011}
}

@article{Croce2020CAD,
  author  = {Croce, Daniele and Gucciardo, Michele and Mangione, Salvatore and Santaromita, Giuseppe},
  title   = {Impact of {LoRa} Imperfect Orthogonality: Analysis of Link-Level Performance},
  journal = {IEEE Communications Letters},
  year    = {2020},
  volume  = {24},
  number  = {4},
  pages   = {796--800},
  doi     = {10.1109/LCOMM.2019.2963372}
}

@article{iglesias2022time,
  title={Time-slotted spreading factor hopping for mitigating blind spots in {LoRa-Based} networks},
  author={Iglesias-Rivera, Alejandro and Van Glabbeek, Roald and Guerra, Erik Ortiz and Braeken, An and Steenhaut, Kris and Cruz-Enriquez, Hector},
  journal={Sensors},
  volume={22},
  number={6},
  pages={2253},
  year={2022},
  publisher={MDPI}
}

@article{islam2023machine,
  title={Machine learning-based {LoRa} localisation using multiple received signal features},
  author={Islam, Khondoker Ziaul and Murray, David and Diepeveen, Dean and Jones, Michael GK and Sohel, Ferdous},
  journal={IET Wireless Sensor Systems},
  volume={13},
  number={4},
  pages={133--150},
  year={2023},
  publisher={Wiley Online Library}
}

@article{shen2023deep,
  title={Deep learning-powered radio frequency fingerprint identification: Methodology and case study},
  author={Shen, Guanxiong and Zhang, Junqing and Marshall, Alan},
  journal={IEEE Communications Magazine},
  volume={61},
  number={9},
  pages={170--176},
  year={2023},
  publisher={IEEE}
}

@article{Ruotsalainen2018LoRaIDS,
  author  = {Ruotsalainen, Lauri and Kullaa, Jukka and Lindqvist, Simo},
  title   = {Machine Learning-Based Detection of Jamming Attacks in Low-Power Wide-Area Networks},
  journal = {IEEE Internet of Things Journal},
  year    = {2018},
  volume  = {5},
  number  = {6},
  pages   = {4619--4628},
  doi     = {10.1109/JIOT.2018.2871782}
}

@article{Kalokidou2022LoRaJamming,
  author  = {V. Kalokidou and M. Nair and M.A. Beach},
  title   = {{LoRaWAN} Performance Evaluation and Resilience under Jamming Attacks},
  journal = {Sensor Signal Processing for Defence Conference (SSPD) 2022},
  year    = {2022}
}

@article{Silva2025ReactiveJamming,
  author  = {J. Silva et al.},
  title   = {Practical Realization of Reactive Jamming Attack on Long-Range Wide-Area Network},
  journal = {Sensors},
  year    = {2025},
  volume  = {25},
  number  = {8},
  pages   = {2383}
}

@inproceedings{proto2024intrusion,
  title={An Intrusion Detection Architecture Based on the Energy Consumption of Sensors Against Energy Depletion Attacks in {LoRaWAN}.},
  author={Proto, Andr{\'e} and Miers, Charles Christian and Carvalho, Tereza Cristina MB},
  booktitle={IoTBDS},
  pages={268--275},
  year={2024}
}

@article{sun2022recent,
  title={Recent advances in {LoRa}: A comprehensive survey},
  author={Sun, Zehua and Yang, Huanqi and Liu, Kai and Yin, Zhimeng and Li, Zhenjiang and Xu, Weitao},
  journal={ACM Transactions on Sensor Networks},
  volume={18},
  number={4},
  pages={1--44},
  year={2022},
  publisher={ACM New York, NY}
}

@inproceedings{halder2025dynamic,
  title={Dynamic Anomaly Threshold based Malicious Behavior Detection in {LoRa}-Assisted Industrial {IoT}},
  author={Halder, Subir and Ghosal, Amrita and Newe, Thomas and Das, Sajal K},
  booktitle = {Proceeding IEEE WoWMoM 2025},
  pages={82--91},
  year={2025},
  organization={IEEE}
}

@article{sagduyu2025adversarial,
  title={Adversarial attack and defense for {LoRa} device identification and authentication via deep learning},
  author={Sagduyu, Yalin E and Erpek, Tugba},
  journal={IEEE Internet of Things Journal},
  year={2025},
  publisher={IEEE}
}

@inproceedings{robinson2023narrowband,
  title={Narrowband interference detection via deep learning},
  author={Robinson, Clifton Paul and Uvaydov, Daniel and D'Oro, Salvatore and Melodia, Tommaso},
  booktitle={ICC 2023-IEEE International Conference on Communications},
  pages={6379--6384},
  year={2023},
  organization={IEEE}
}

@inproceedings{huang2019experimental,
  title={Experimental evaluation of jamming threat in {LoRaWAN}},
  author={Huang, Chin-Ya and Lin, Ching-Wei and Cheng, Ray-Guang and Yang, Shanchieh Jay and Sheu, Shiann-Tsong},
  booktitle={2019 IEEE 89th Vehicular Technology Conference (VTC2019-Spring)},
  pages={1--6},
  year={2019}
}

@inproceedings{dossa2025impact_pimrc,
  title={Impact of Reactive Jamming Attacks on {LoRaWAN}: a Theoretical and Experimental Study},
  author={Dossa, Amavi and Burg, Andreas and Amhoud, El Mehdi},
  booktitle={IEEE 36th Annual International Symposium on Personal, Indoor, and Mobile Radio Communications (PIMRC)},
  pages={1--6, 2025},
   year={2025}
}

@article{sciancalepore2023jamming,
  title={Jamming detection in low-ber mobile indoor scenarios via deep learning},
  author={Sciancalepore, Savio and Kusters, Fabrice and Abdelhadi, Nada Khaled and Oligeri, Gabriele},
  journal={IEEE Internet of Things Journal},
  volume={11},
  number={8},
  pages={14682--14697},
  year={2023},
  publisher={IEEE}
}

@inproceedings{alhazbi2023bloodhound,
  title={Bloodhound: Early detection and identification of jamming at the phy-layer},
  author={Alhazbi, Saeif and Sciancalepore, Savio and Oligeri, Gabriele},
  booktitle={2023 IEEE 20th Consumer Communications \& Networking Conference (CCNC)},
  pages={1033--1041},
  year={2023},
  organization={IEEE}
}

@article{saxena2022rss,
  title={{RSS} based multistage statistical method for attack detection and localization in {IoT} networks},
  author={Saxena, Shubham and Pandey, Ankur and Kumar, Sudhir},
  journal={Pervasive and Mobile Computing},
  volume={85},
  pages={101648},
  year={2022},
  publisher={Elsevier}
}

\end{document}